\documentclass[conference]{IEEEtran}
\usepackage[T1]{fontenc}
\usepackage{cite}
\usepackage{graphicx}
\usepackage{textcomp}
\usepackage{url}

\begin{document}
\title{Cardiotocography and Registry Data for Predicting Neonatal Outcomes in a Real-World Cohort}
\author{
\IEEEauthorblockN{Xinqi Bao\textsuperscript{1,2}, Lukas Uggla\textsuperscript{1},
Sophia Brismar Wendel\textsuperscript{2}, Max Gordon\textsuperscript{2},
and Saikat Chatterjee\textsuperscript{1}}
\IEEEauthorblockA{\textsuperscript{1} KTH Royal Institute of Technology, Stockholm, Sweden\\
\textsuperscript{2} Karolinska Institutet, Stockholm, Sweden}
}
\maketitle

\begin{abstract}
Anticipating neonatal outcomes during intrapartum monitoring could help clinical teams prepare for assessment and support. This study aimed to examine how well cardiotocography (CTG) predicts low Apgar score (\textless{}7) and how much maternal registry data add to that prediction in the real-world cohort. The cohort comprised 30,871 births at public hospitals in the Stockholm region, together with the registry data from Swedish Pregnancy Register. A temporal convolutional network was trained to learn the CTG representations. In 4,629 local test cases, it achieved an AUROC of 0.689 and average precision (AP) of 0.121, showing discrimination. When adding the registry data to the CTG feature representations, it further increased the performance with the AUROC to 0.763 and AP to 0.207. Besides, in the registry effect analysis, older maternal age, higher body mass index, and prior cesarean delivery were associated with higher odds of low Apgar, while greater parity and taller maternal stature were associated with lower odds. These findings provide real-world evidence for interpreting CTG and predicting neonatal outcomes.
\end{abstract}


\section{Introduction}

Cardiotocography (CTG) is an important tool for intrapartum fetal monitoring. It continuously records fetal heart rate (FHR) and uterine contractions (TOCO) and helps identify fetuses at risk of hypoxia. Midwives assess the FHR baseline and variability relative to contractions. For instance, shallow decelerations that coincide with contractions are generally benign when variability is normal. Recurrent late decelerations, in which the FHR reaches its lowest point after a contraction peaks, may indicate reduced fetal oxygenation. When a tracing looks abnormal, the clinical team considers labor progress and other findings before deciding whether to change maternal position, reduce or stop oxytocin, or expedite delivery \cite{ref01}. CTG patterns may also provide information about the newborn's condition at birth.

The Apgar score describes a newborn's condition shortly after birth on a scale of 0 to 10. It reflects the infant's skin color, heart rate, response to stimulation, muscle tone, and respiration \cite{ref02}. A score below 7 at 1 minute indicates a less favorable immediate condition \cite{ref02}. The rate of low 1-minute Apgar scores varies across birth cohorts. In a population-wide maternity cohort in Northern Ireland, 7.8\% of infants with a recorded 1-min score had a score below 7 \cite{ref03}. In a hospital cohort of term singleton vaginal births in Quanzhou, China, the rate was 3.2\% \cite{ref04}. Such differences raise the question of how well prediction models developed in one cohort generalize to other clinical settings.

Estimating the neonatal outcomes during intrapartum monitoring could help the clinical team prepare for delivery. Chiou et al. used the CTGs from the public CTU-UHB database to predict a low 1-min Apgar score and reported an AUROC of 0.69 \cite{ref05}. Ogasawara et al. reported an AUROC of 0.68 and  Lin et al. reported an AUROC of 0.718 using the same database \cite{ref06,ref07}. The database contains 552 recordings \cite{ref08}, and 68 infants (12.3\%) had a low 1-minute score \cite{ref05}. The sample size is small, and its low-score proportion is higher than the rates reported in most real-world cohorts \cite{ref03,ref04,ref09,ref10}. Whether the same performance holds in a larger real-world cohort remains uncertain. Maternal characteristics such as body mass index (BMI), height, and parity have also been reported that associated with low Apgar scores \cite{ref04,ref11}. However, adding clinical variables did not improve low Apgar prediction in the study by Chiou et al. \cite{ref05}.  While, another study found that adding gestational age improved classification for a different Apgar-based outcome \cite{ref12}. Whether clinical information improves prediction in routine practice remains an open question.

This study linked intrapartum CTG recordings from Stockholm hospitals to Swedish registry data. The study had two aims. The first was to develop a model to predict neonatal outcomes in a large real-world cohort and assess whether registry information improved prediction. The second was to examine which registry factors were associated with low Apgar scores.

\section{Methods}

\subsection{Study Cohort and Preprocessing}

The Swedish Ethical Review Authority approved the study (Dnr 2022-05948-01). The CTG data came from several public hospitals in Region Stockholm, Sweden. Registry information was obtained from the Swedish Pregnancy Register \cite{ref13} and the Swedish Neonatal Quality Register \cite{ref14} for 2015--2022. After duplicate records were removed, each pregnancy contributed its last available CTG segment. The segment ended at the last nonzero FHR reading and covered up to 60 minutes. Eligibility required at least 20 minutes of FHR readings across that window. The median duration of usable FHR data was 51.7 minutes. The final analysis dataset comprised 30,871 records from 29,009 mothers, and 1,486 (4.82\%) scored below 7 in 1-min Apgar.

The records are grouped by mother and stratified by low Apgar status, with an approximate 70:15:15 split into training (21,607 records), validation (4,632), and internal test (4,632) sets. All records from the same mother were assigned to one set. The outcome was obtained from the registry. A 1-min Apgar score below 7 defined a positive case, and scores of 7--10 served as the comparison group. Table~\ref{tab:cohort} summarizes the study cohort.

\begin{table}[!t]
\centering
\caption{Characteristics of the study cohort}
\label{tab:cohort}
\footnotesize
\begin{tabular*}{\columnwidth}{@{\extracolsep{\fill}}lr@{}}
\hline
\textbf{Characteristic} & \textbf{Overall (N = 30,871)} \\
\hline
1-min Apgar \textless{}7 & 1,486 (4.82\%) \\
Usable CTG duration, min & 51.7 [39.9--57.4] \\
Gestational age at delivery, weeks & 40.1 [39.1--41.0] \\
Preterm birth (\textless{}37 weeks) & 1,630 (5.3\%) \\
Maternal age, years & 32 [29--36] \\
Maternal BMI at registration, kg/m\textsuperscript{2} & 23.3 [21.2--26.3] \\
Maternal height, cm & 166 [162--170] \\
Nulliparity & 15,830 (51.3\%) \\
Recorded prior cesarean delivery & 2,607 (8.4\%) \\
\hline
\end{tabular*}
\par\smallskip
\begin{minipage}{\columnwidth}
\footnotesize
Values are median [25th--75th percentile] or n (\%), based on available records. Usable CTG duration is the cumulative time with positive fetal heart rate readings in the retained segment.
\end{minipage}
\end{table}

\subsection{Inputs and Models}

\begin{figure}[!t]
\centering
\includegraphics[width=\columnwidth,trim=11.312bp 0.000bp 4.730bp 19.395bp,clip]{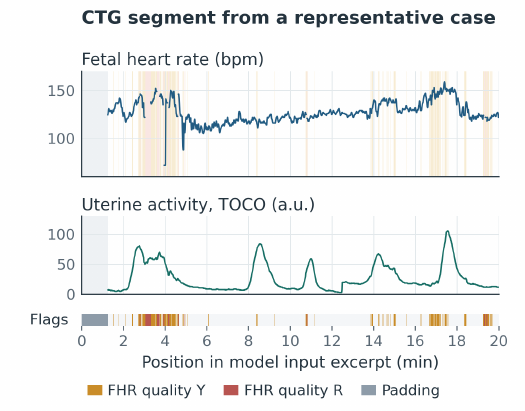}
\caption{A 20-min CTG segment from a representative case. The upper and lower traces show fetal heart rate and uterine activity. The bottom strip marks device signal quality and left padding.}
\label{fig:ctg}
\end{figure}

The CTG recordings were processed at one-second resolution (1 Hz). Up to 3,600 observation positions were retained and it was padded at the beginning for the shorter sequences. The model received five channels: FHR, TOCO, two device quality indicators (yellow for intermediate and red for poor signal quality), and a padding indicator. Fig.~\ref{fig:ctg} shows a CTG segment from a representative case in the cohort.

\begin{figure*}[!t]
\centering
\includegraphics[width=\textwidth]{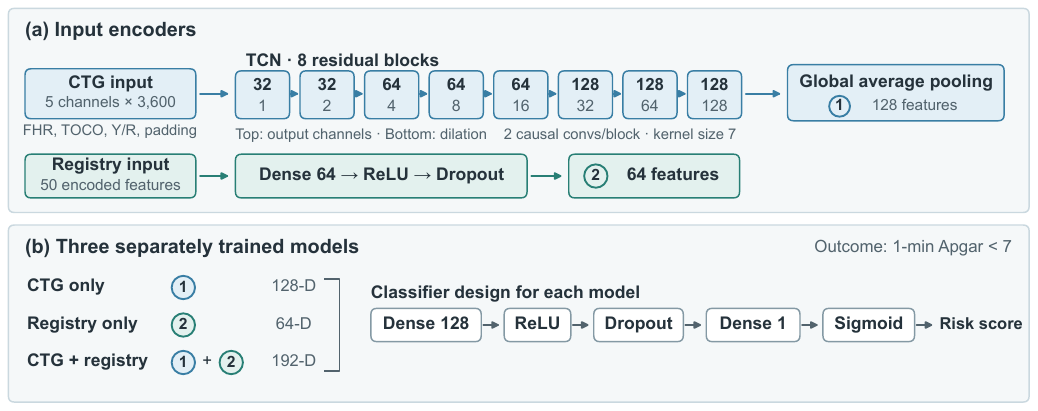}
\caption{Prediction of a low 1-minute Apgar score. (a) The CTG encoder summarizes the tracing (\textcircled{\scriptsize 1}), and the registry encoder summarizes maternal and pregnancy characteristics (\textcircled{\scriptsize 2}). (b) The three classifiers take \textcircled{\scriptsize 1}, \textcircled{\scriptsize 2}, or both as input. FHR, fetal heart rate. TOCO, uterine activity. TCN, temporal convolutional network. ReLU, rectified linear unit.}
\label{fig:architecture}
\end{figure*}

The CTG encoder was a temporal convolutional network (TCN) \cite{ref15} with eight residual blocks, a kernel width of 7, and dilation factors from 1 to 128. Global average pooling yielded 128 features (Fig.~\ref{fig:architecture}(a)).

The registry inputs included maternal age, parity, height, BMI, Alcohol Use Disorders Identification Test (AUDIT) score \cite{ref16}, education, smoking, prior cesarean delivery, and gestational age at delivery. Missing numerical values were filled with the corresponding training-set medians. Categorical variables were indicator-encoded, and missingness was retained. The 50 encoded features were passed through a multilayer perceptron to obtain 64 features (Fig.~\ref{fig:architecture}(a)).

To assess the predictive performance of each data source, the CTG-only and registry-only classifiers passed their respective feature vectors directly to a binary classification head. To assess performance with both sources, the combined classifier concatenated the two feature vectors before using the same head architecture to estimate the probability of low Apgar (Fig.~\ref{fig:architecture}(b)).

\subsection{Training and Evaluation}

All three models used the same data split. Training used binary cross-entropy, sampling at the observed class proportions, and the AdamW optimizer. The learning rate was \(5 \times 10^{-4}\), weight decay was \(10^{-4}\), and batch size was 128. Training ran for 10 to 100 epochs, with early stopping after 10 epochs without improvement in validation average precision (AP). Each configuration was trained with three random seeds (51, 52, and 53). The three predicted probabilities were averaged and the estimated 95\% confidence intervals (CIs) used 1,000 bootstrap resamples.

AUROC measured how often the model ranked an infant with a low score above an infant with a score of 7 or higher to evaluate overall discrimination. Considering the low prevalence of low Apgar scores, AP is also reported to assess how well low-score cases were concentrated among infants ranked at higher risk \cite{ref17}.

\subsection{Registry Factor Analysis}

Multivariable logistic regression estimated the association between each registry factor and a low 1-minute Apgar score in the combined training and validation sets. A restricted cubic spline allowed the association with gestational age at delivery to change across weeks \cite{ref18}. All other continuous variables entered as linear terms. Results are expressed as adjusted odds ratios (aORs) with 95\% CIs, using 40 weeks as the reference for comparisons by gestational age.

\section{Results}

\subsection{Predictive Value of CTG and Registry Data}

In the internal test set, 228 of the 4,629 cases with a recorded score (4.93\%) had a low Apgar score. As shown in Table~\ref{tab:performance}, AUROC was 0.689 for CTG alone and 0.711 for registry data alone. AP was also higher for registry data alone than for CTG alone (0.169 vs. 0.121). Combining both inputs further improved performance, yielding an AUROC of 0.763 and an AP of 0.207.

\begin{table}[!t]
\centering
\caption{Prediction of a low 1-minute Apgar score in the local test set}
\label{tab:performance}
\footnotesize
\begin{tabular*}{\columnwidth}{@{\extracolsep{\fill}}lrr@{}}
\hline
Model & AUROC (95\% CI) & AP (95\% CI) \\
\hline
CTG only & 0.689 (0.654--0.728) & 0.121 (0.094--0.163) \\
Registry only & 0.711 (0.675--0.746) & 0.169 (0.127--0.223) \\
CTG + registry & \textbf{0.763} (0.732--0.793) & \textbf{0.207} (0.166--0.267) \\
\hline
\end{tabular*}
\end{table}

\subsection{Registry Factors Associated with Low Apgar}

\begin{figure}[!t]
\centering
\includegraphics[width=\columnwidth]{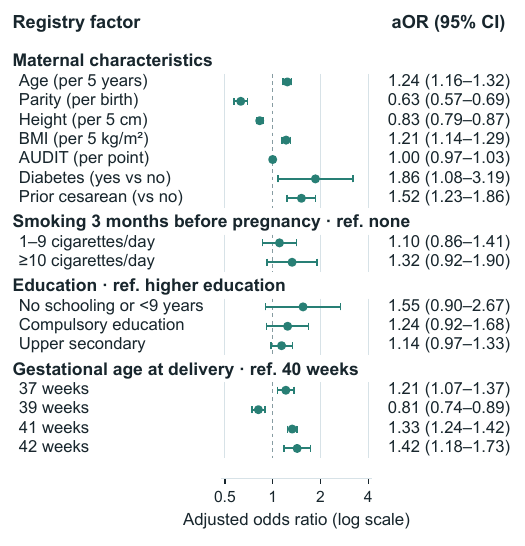}
\caption{Associations between registry factors and low 1-min Apgar. Points are adjusted odds ratios (aORs), horizontal lines indicate 95\% confidence intervals, and the dashed line marks an aOR of 1.}
\label{fig:registry}
\end{figure}

The training and validation sets contained 26,239 records, including 1,258 cases with scores below 7. The regression results are shown in Fig.~\ref{fig:registry}. An aOR above 1 indicates higher odds of low Apgar. The aOR was 1.24 per 5-year increase in maternal age, 1.21 per 5 kg/m\textsuperscript{2} increase in BMI, and 1.52 for a history of cesarean delivery. The point estimate for diabetes was 1.86, with a wide confidence interval. An aOR below 1 indicates lower odds of low Apgar. The aOR was 0.63 per additional prior birth and 0.83 per 5 cm increase in maternal height.

Compared with nonsmokers, mothers who reported smoking 1--9 cigarettes per day three months before pregnancy had an aOR of 1.10. For those who reported at least 10 cigarettes per day, the aOR was 1.32. Compared with higher education, point estimates ranged from 1.55 for less than nine years of schooling to 1.14 for upper secondary education. Compared with delivery at 40 weeks, the aORs at 37, 41, and 42 weeks were 1.21, 1.33, and 1.42, respectively.

\section{Discussion}

This study used a large real-world CTG cohort to predict neonatal condition at birth. CTG alone distinguished some low-Apgar cases in the internal test set, with an AUROC of 0.689. Its AP of 0.121 was 2.45 times the test-set prevalence of low Apgar. Performance still falls short of what is needed for clinical use, where any alert threshold must balance sensitivity and specificity. The performance was generally close to the researches using public dataset \cite{ref05,ref06,ref07}. CTG alone provides limited information for this task. In addition to heart rate, Apgar assesses newborn signs such as respiration and muscle tone \cite{ref02}, while CTG measures the FHR pattern in relation to uterine contractions. Future studies could compare CTG performance for outcomes more directly related to fetal hypoxia, such as umbilical arterial blood pH \cite{ref05}.

Adding registry information improved prediction, increasing AUROC to 0.763 and AP to 0.207. Registry information complemented the CTG signal and achieved an AUROC of 0.711 on its own. In a small, imbalanced cohort, some clinical categories or ranges of numerical values may contain too few low-Apgar cases for a model to learn stable associations. This may partly explain the lower AUROC observed by Chiou et al. after adding clinical information to CTG \cite{ref05}. In the larger cohort of this study, adding registry information increased both AUROC and AP in the validation and internal test sets. The registry inputs mainly described maternal characteristics and obstetric history. Future studies could test whether adding clinical information available during labor, such as preeclampsia, prelabor rupture of membranes, and maternal fever \cite{ref08}, further improves prediction and helps inform intrapartum decisions.

Several associations in the registry analysis were in line with clinical expectations and prior studies \cite{ref04,ref07}. Point estimates indicated higher odds of low Apgar with older maternal age, higher BMI, diabetes, heavier smoking before pregnancy, and prior cesarean delivery. The estimated odds were lower with greater parity, taller maternal stature, and higher educational attainment. At some earlier and later gestational ages, the estimated odds were higher than at 40 weeks. These results can help identify factors to examine in future clinical studies.

\section{Conclusion}

In this Stockholm birth cohort, the last available intrapartum CTG tracing showed modest discrimination for a 1-minute Apgar score below 7. Combining CTG with maternal registry information yielded higher AUROC and AP than either source alone in the internal test set. Older maternal age, higher BMI, and prior cesarean delivery were associated with higher odds of a low score. Greater parity and taller maternal stature were associated with lower odds.

\bibliographystyle{IEEEtran}
\bibliography{references}

\end{document}